\documentclass[letterpaper,journal]{IEEEtran}
\usepackage[T1]{fontenc}
\usepackage{amsmath,amssymb}
\usepackage{graphicx,cite}
\usepackage{tikz}
\usepackage{styles/protocol}
\usepackage[hidelinks,unicode]{hyperref}
\ifdefined\pdfgentounicode
  \input{glyphtounicode}
\fi
\hypersetup{pdftitle={A New Lower Bound on Oblivious Transfer Capacity via Reverse Reconciliation},
  pdfauthor={Shoya Koyama and Shun Watanabe}}
\newtheorem{theorem}{Theorem}

\newtheorem{corollary}{Corollary}
\newcommand{\COT}{C_{\mathrm{OT}}}
\newcommand{\BSC}{\mathrm{BSC}}
\newcommand{\Bern}{\mathrm{Bern}}
\newcommand{\viewA}{V_{\mathrm{Alice}}}
\newcommand{\viewB}{V_{\mathrm{Bob}}}
\newcommand{\preV}{\mathchoice{}{\rule{0pt}{1.1em}}{}{}\widetilde V}
\newcommand{\preA}{\preV_{\mathrm{Alice}}}
\newcommand{\preB}{\preV_{\mathrm{Bob}}}
\newcommand{\bb}{\bar B}
\newcommand{\F}{\mathbb F_2}
\newcommand{\unif}{P_{\mathrm{unif}}}
\newcommand{\tv}{d_{\mathrm{var}}}
\newcommand{\dec}{\mathrm{Dec}}
\newcommand{\pub}{\Pi}
\begin{document}
\title{A New Lower Bound on Oblivious Transfer Capacity
via Reverse Reconciliation}
\author{Shoya Koyama and Shun Watanabe%
\thanks{The authors are with Tokyo University of Agriculture and Technology,
Tokyo, Japan.}}
\maketitle

\begin{abstract}
We propose a general construction for one-out-of-two string
oblivious transfer over discrete memoryless channels against
passive adversaries. Our construction uses the channel directly,
without emulating a generalized erasure channel. It combines
channel-specific preprocessing with a common protocol based on
linear universal hashing. In information reconciliation, the
sender decodes two candidate sequences with vanishing error
probability without learning the receiver's choice. Under a
symmetry condition on the observations generated by preprocessing, we
derive a lower bound on the oblivious transfer capacity in terms
of the difference between two conditional entropies.
For the binary symmetric channel with crossover probability $p$,
we obtain the lower bound $h(2p(1-p))-h(p)$ bits per use, where
$h$ is the binary entropy function. For a range of $p$, this bound
exceeds the rates of all the erasure emulation schemes we evaluated.
At $p\simeq 0.06844$, the relative gain over the largest of these
rates is approximately $78.36\%$.
For the ternary typewriter channel, the same protocol with
explicit single-letter preprocessing achieves the known
upper bound of $\log_2 3-1$ bits per channel use.
We thus determine the oblivious transfer capacity of this
channel.
\end{abstract}


\section{Introduction}\label{sec:intro}

\IEEEPARstart{O}{blivious} transfer (OT)~\cite{rabin} is a fundamental
primitive in secure computation~\cite{kilian}. We consider two-party
1-out-of-2 string OT~\cite{egl,c87} against passive adversaries.
The sender Alice holds two strings, and the receiver Bob chooses
one of them. Bob should learn the chosen string and nothing about
the other, while Alice should learn nothing about his choice.
OT can be realized with information-theoretic security over noisy
channels~\cite{ck,c97,cmw,ikopsw}. The supremum of achievable
OT rates, measured in bits per channel use, is called the
\emph{OT capacity} of the channel~\cite{nw}.

Ahlswede and Csisz\'ar~\cite[Th.~1]{ac} derived a general upper
bound on the OT capacity of discrete memoryless channels (DMCs).
Rao and Prabhakaran~\cite[Th.~1]{rp} subsequently improved this
bound for some channels. On the achievability side, a common
approach is to emulate a generalized erasure channel (GEC) and
then apply an OT protocol for the GEC~\cite{ac,swy,sw}.
In recent years, both recursive erasure emulation~\cite{swy}
and polarization combined with interactive key agreement~\cite{sw}
have improved the lower bound on the OT capacity of the binary
symmetric channel (BSC).

For channels without erasures, however, emulating a GEC may
reduce the achievable OT rate. This motivates the study of OT
protocols that directly exploit the input--output relation of
the underlying channel~\cite{kwit,isita}.

For example, a single use of the \mbox{$4$-ary} typewriter channel
suffices for perfect one-bit OT~\cite{ww}. In the capacity-achieving
protocol of Ahlswede and Csisz\'ar~\cite[Example~4]{ac}, each input
symbol is assigned two binary labels, and each output symbol
determines exactly one of them. This example illustrates how the
combinatorial structure of a channel can be exploited directly
for OT.

By combining nonbinary labels with privacy amplification,
we extended this labeling scheme to the $m$-ary typewriter
channel and determined its OT capacity for every even
\mbox{$m\geq 4$}~\cite[Th.~1]{isita}. For odd $m$, restricting
the input to two adjacent symbols emulates a binary erasure
channel and yields an OT rate of $1/2$ bit per channel use.
Our labeling scheme improved upon $1/2$ bit per channel use
for every odd $m\geq 5$~\cite[Th.~2]{isita}. For $m=3$,
however, the scheme achieved only $1/2$ bit per channel use.
This left open whether a higher OT rate was achievable
for the ternary typewriter channel.

\subsection{Our Contributions}

In this paper, we propose a general OT construction for DMCs
without GEC emulation. Our construction consists of channel-specific
preprocessing followed by a common OT protocol based on
information reconciliation and privacy amplification.

A key feature of our construction is
\emph{reverse reconciliation}.\footnote{The term
\emph{reverse reconciliation} is also used in quantum key
distribution, where Alice reconciles her data with Bob's
measurement outcomes to establish a shared secret
key~\cite{grosshans2003}.}
Bob sends a hash value to Alice, the OT sender, who acts
as the decoder. Using her observations as side information,
Alice recovers two candidate sequences without learning
which one Bob actually holds. We accomplish this by
exploiting the linearity of universal hash functions together
with a conditional symmetry property of the random variables
generated by preprocessing.

Under this symmetry condition, we derive a general lower bound
on the OT capacity in terms of the positive part of the difference
between two conditional entropies (Theorem~\ref{thm:main}).
The first measures the randomness available for privacy
amplification, while the second represents the cost of
information reconciliation. We apply our construction to the
following two channels.

\emph{Binary symmetric channel.}
For the BSC with crossover probability $0\leq p\leq 1/2$,
we establish the lower bound
\[
  \COT(\BSC(p)) \geq h(2p(1-p))-h(p),
\]
where $h$ denotes the binary entropy function. For a range of
$p$, this bound exceeds the achievable rates of all the GEC
emulation schemes evaluated in this paper.
For all sufficiently small $p>0$, our bound also exceeds
the lower bound obtained by Mergen~\cite{mergen}
in independent and concurrent work.

\emph{Ternary typewriter channel.}
We determine the OT capacity of the ternary typewriter
channel $W_3$ as
\[
  \COT(W_3)=\log_2 3-1.
\]
With explicit single-letter preprocessing, the same protocol
as for the BSC achieves this capacity, matching the upper
bound of Ahlswede and Csisz\'ar~\cite[Th.~1]{ac}.

\subsection{Development of This Work}

The present work grew out of our study of typewriter
channels. We reported preliminary results in our SITA~2026
paper~\cite{sita} and our SCIS~2027 manuscript~\cite{scis},
both of which are non-refereed.

To address the question raised above for the ternary
typewriter channel, we introduced a \emph{multi-letter
labeling scheme} in~\cite{sita}. By jointly labeling pairs
of output symbols, we achieved an OT rate strictly greater
than $1/2$ bit per channel use. We subsequently showed
in~\cite[Th.~1]{scis}, using the probabilistic method,
that there exists a sequence of multi-letter labelings
whose achievable rates approach the upper bound of
$\log_2 3-1$ bits per channel use.

A key insight that emerged from these investigations is that
the multi-letter labeling scheme admits an interpretation as
zero-error source coding with side information at the decoder.
In this interpretation, Alice, the OT sender, plays the role
of the decoder. For each admissible input block of length $k$, the $2^k$
possible output blocks are assigned distinct $k$-bit labels.
Using her channel inputs as side information, Alice can therefore
recover the output blocks corresponding to two candidate labels
without learning which one Bob actually observed.

The labeling scheme is designed so that Alice can recover both
candidate sequences without error. Consequently, no additional
communication for information reconciliation is required.
However, imposing this zero-error requirement restricts the
choice of labelings and may limit the amount of randomness
available for privacy amplification at a given block length.

This observation leads to a natural question.
\emph{Is it always advantageous to eliminate the need for
additional information reconciliation?}

Allowing some uncertainty to remain at Alice after preprocessing
may leave Bob with greater uncertainty about the other candidate
sequence. If the resulting gain in randomness available for
privacy amplification exceeds the cost of resolving Alice's
uncertainty through information reconciliation, a higher OT rate
can be achieved. This suggests that the two quantities should
be considered jointly when designing the preprocessing.

We encountered a similar structure when investigating the OT
capacity of the BSC, for which we initially obtained the lower
bound presented in this paper through a more involved interactive
protocol. In that protocol, Alice could also recover two candidate
sequences without learning which one Bob actually held.
This common structure motivated us to seek a unified construction
based on information reconciliation.

A difficulty arises, however, when applying information
reconciliation in this setting. Bob knows only one of the two
candidate sequences, whereas Alice must recover both. Moreover,
Bob must provide Alice with sufficient information for decoding
without revealing which of the two candidates he actually holds.

We overcome this difficulty by exploiting the linearity of
universal hash functions. Alice knows the bitwise difference
between the two candidate sequences and sends its hash to Bob.
By linearity, Bob can compute the hash of the other candidate
without recovering the candidate itself. He then sends one of
the two hashes to Alice according to his choice. Under the
conditional symmetry property, the two hashes have the same
distribution given Alice's observations and the hash function,
thereby preserving the privacy of Bob's choice.

The hash returned by Bob serves as a Slepian--Wolf codeword.
Using her observations as side information, Alice recovers
the candidate sequence corresponding to the received hash
with vanishing error probability and obtains the other by
adding the difference. Since the hash of the difference sent
by Alice has the same length as the codeword returned by Bob,
the number of bits required for reconciliation also bounds
the loss of randomness available for privacy amplification
due to Alice's message.

In this way, we generalize the underlying idea of the
multi-letter labeling scheme by replacing zero-error decoding
based on combinatorial labelings with Slepian--Wolf coding
based on linear universal hashing. For the ternary typewriter
channel, this allows us to attain the OT capacity with explicit
single-letter preprocessing, avoiding the need to establish
the existence of suitable multi-letter labelings through the
probabilistic method. The same principle also yields an improved
lower bound on the OT capacity of the BSC.

\section{Preliminaries}\label{sec:pre}
\subsection{Notation}
All alphabets are finite. We denote random variables by capital
letters such as $X$ and $Y$, and their realizations by lowercase
letters such as $x$ and $y$. We write $X^n=(X_1,\ldots,X_n)$.
The marginal, joint, and conditional distributions are denoted by
$P_X$, $P_{XY}$, and $P_{Y|X}$, respectively.

We write $H(X)$, $H(X|Y)$, $I(X\wedge Y)$, and $I(X\wedge Y|Z)$ for entropy,
conditional entropy, mutual information, and conditional mutual
information, respectively. All logarithms are to base two unless
written $\ln$.
The binary entropy is $h(p)=-p\log p-(1-p)\log(1-p)$ with
$0\log 0=0$. We write $[x]^+=\max\{x,0\}$ and
\[
 \tv(P,Q)=\tfrac12\sum_x |P(x)-Q(x)|.
\]
We denote the uniform distribution on the relevant alphabet by
$\unif$. Juxtaposition of laws
denotes a product. We view $\{0,1\}^m$ as $\F^m$ for linear operations. Addition is denoted by
$\oplus$ and $bv$ denotes scalar multiplication by $b\in\F$.

\subsection{Oblivious Transfer and OT Capacity}
Let $W=P_{Y|X}$ be a discrete memoryless channel (DMC) with input
alphabet $\mathcal X$ and output alphabet $\mathcal Y$. Using $W$
$n$ times, Alice and Bob wish to realize 1-out-of-2 string oblivious
transfer (OT) of length $\ell$.

The sender Alice holds two independent uniform strings
$K_0,K_1\in\{0,1\}^\ell$, and the receiver Bob holds a uniform
choice bit $B\in\{0,1\}$ independent of $(K_0,K_1)$. Bob should
recover $K_B$ without learning anything about $K_{\bb}$, where
$\bb=1-B$. Alice should learn nothing about $B$.

The parties have access to $n$ uses of $W$ from Alice to Bob,
unlimited interactive public discussion over a noiseless channel,
and private randomness. Public discussion may take place before,
between, and after channel uses. We consider passive adversaries,
so both parties follow the protocol but may use their entire views
to infer the other party's private information.

Let $X^n$ and $Y^n$ denote the channel inputs and outputs,
$\pub$ the entire public transcript, and $R_A$ and $R_B$ the
private randomness of Alice and Bob, respectively. We assume that
$R_A$ and $R_B$ are mutually independent and independent of
$(K_0,K_1,B)$ and the channel randomness. The final views of
Alice and Bob are
\begin{align*}
 \viewA&=(K_0,K_1,X^n,R_A,\pub),\\
 \viewB&=(B,Y^n,R_B,\pub).
\end{align*}
Bob outputs an estimate $\widehat K_B$ of $K_B$ based on $\viewB$.

For $0\le\epsilon,\delta_1,\delta_2<1$, a protocol realizes
$(\epsilon,\delta_1,\delta_2)$-secure OT of length $\ell$ against
a passive adversary if
\begin{align}
 \Pr[\widehat K_B\ne K_B]&\le\epsilon,\label{eq:corr}\\
 \tv(P_{K_{\bb} \viewB},P_{K_{\bb}}P_{\viewB})&\le\delta_1,\label{eq:send}\\
 \tv(P_{B \viewA},P_B P_{\viewA})&\le\delta_2.\label{eq:rec}
\end{align}
These conditions express correctness, sender privacy (secrecy of
$K_{\bb}$), and receiver privacy (secrecy of $B$), respectively. If
$\epsilon=\delta_1=\delta_2=0$, the protocol realizes perfect OT.

A rate $R$ is achievable if, for every $\epsilon,\delta_1,\delta_2>0$
and all sufficiently large $n$, there exists an
$(\epsilon,\delta_1,\delta_2)$-secure OT protocol of length $\ell$
with $\ell/n\ge R$. The OT capacity $\COT(W)$ is the supremum
of all achievable rates.

\subsection{Known Upper Bounds}
The following upper bounds are due to Rao and
Prabhakaran~\cite[Th.~1]{rp} and Ahlswede and
Csisz\'ar~\cite[Th.~1]{ac}, respectively.
\begin{align}
 \COT(W)&\le\max_{P_X}\min_{Q-X-Y}
 \{I(X\wedge Q|Y)+I(X\wedge Y|Q)\}\label{eq:rp}\\
 &\le\max_{P_X}\min\{I(X\wedge Y),H(X|Y)\}.\label{eq:ac}
\end{align}
Here $Q-X-Y$ denotes a Markov chain, with
$|\mathcal Q|\le|\mathcal X||\mathcal Y|+2$. Taking $Q$ constant
or $Q=X$ in~\eqref{eq:rp} gives~\eqref{eq:ac}.

By continuity of entropy, both upper bounds apply to our security
definition~\cite[Remark~1]{ac}, \cite[Def.~1]{rp}.

\subsection{Universal Hash Families}
A finite family $\mathcal F$ of functions from $\mathcal X$ to
$\{0,1\}^m$ is called a \emph{universal hash family} (UHF)~\cite{cw},
\cite[Sec.~4.2]{twbook} if, for $F$ chosen uniformly from
$\mathcal F$ and every pair of distinct $x,x'\in\mathcal X$,
\[
 \Pr[F(x)=F(x')]\le 2^{-m}.
\]
When $\mathcal X$ is a binary vector space, we call the UHF
\emph{linear} if, for every $F\in\mathcal F$ and all
$x,x'\in\mathcal X$,
\begin{equation}
 F(x\oplus x')=F(x)\oplus F(x').\label{eq:lin}
\end{equation}
For example, the maps $x\mapsto Ax$ with $A$ ranging over all
$m\times n$ binary matrices form a linear UHF.

\subsection{Information Reconciliation and Privacy Amplification}\label{sec:irpa}
We use universal hashing for both Slepian--Wolf coding~\cite{slepian}
and privacy amplification~\cite{bbr,bbcm}. We follow the formulations
in~\cite[Chs.~6 and~7, Sec.~10.2]{twbook}.
Let $(X^n,Y^n)$ be an i.i.d.\ pair with
single-letter distribution $P_{XY}$ and fix $\Delta>0$.

For information reconciliation, let $F$ be chosen uniformly from
a UHF with $\kappa$ output bits, independently of
$(X^n,Y^n)$. If
\[
 \kappa\ge\lceil n(H(X|Y)+\Delta)\rceil,
\]
then $X^n$ can be recovered from $(Y^n,F,F(X^n))$ with vanishing
error probability.

For privacy amplification, suppose that, in addition to $F$, a
$\kappa$-bit message $\Phi$ is made public. Let $G$ be chosen uniformly
from a UHF with $\ell$ output bits, independently
of $(X^n,Y^n,F,\Phi)$. If
\[
 \ell\le\lfloor n(H(X|Y)-\Delta)\rfloor-\kappa,
\]
then $G(X^n)$ is asymptotically uniform and independent of
$(Y^n,F,\Phi,G)$. This follows by combining the general
leftover hash lemma with the i.i.d.\ bound on smooth conditional
min-entropy~\cite[Secs.~7.5 and~7.6]{twbook}.

\section{General Achievability Scheme}\label{sec:general}
Our scheme consists of channel-specific \emph{preprocessing}
followed by a \emph{common OT protocol} based on linear universal
hashing.

\subsection{Preprocessing}
During preprocessing, Alice and Bob generate binary
vectors $D$ and $Z$, respectively, such that adding $D$ to $Z$
preserves its distribution given Alice's entire view.

The parties use $W$ once, with private randomness and possibly
public discussion, independently of $(K_0,K_1,B)$. Let $\preA$ and
$\preB$ denote their respective views at the end of preprocessing,
including their private randomness, channel input or output, and
the public transcript. For deterministic maps $f_A$ and $f_B$, let
\[
 D=f_A(\preA),\qquad Z=f_B(\preB),\qquad D,Z\in\F^r.
\]
We require the following \emph{conditional symmetry}:
\begin{equation}
 \boxed{P_{Z|\preA}=P_{Z\oplus D|\preA}.}\label{eq:sym}
\end{equation}
Sections~\ref{sec:bsc} and~\ref{sec:ternary} describe how Alice
and Bob generate $D$ and $Z$ for the BSC and the ternary
typewriter channel, respectively.

\subsection{Key Idea of the Common OT Protocol}
After $n$ independent repetitions of the preprocessing step,
Alice knows $D^n$ and Bob knows $Z^n$. We want Alice to recover
two sequences in an order determined by Bob's choice $B$,
\begin{equation}
 Z_0^n=Z^n\oplus BD^n,\qquad
 Z_1^n=Z^n\oplus \bb D^n.
 \label{eq:targets}
\end{equation}
This ordering places Bob's own sequence in position $B$, since
\begin{equation}
 Z_B^n=Z^n,\qquad Z_{\bb}^n=Z^n\oplus D^n.
 \label{eq:ordered}
\end{equation}

Bob knows $Z^n$ but in general cannot compute the other candidate
$Z^n\oplus D^n$ because he does not know $D^n$.
The key observation is that he can still compute the hashes of
both candidates.

Alice chooses $F$ uniformly from a linear UHF and sends Bob
$(F,\Phi)$, where $\Phi=F(D^n)$. Bob computes $F(Z^n)$ locally.
By linearity~\eqref{eq:lin}, adding $\Phi$ gives him
\[
 F(Z^n)\oplus\Phi
 =F(Z^n)\oplus F(D^n)
 =F(Z^n\oplus D^n).
\]
Bob then selects one of the two hashes according to $B$ and sends
\[
 M=F(Z^n)\oplus B\Phi=F(Z_0^n).
\]
Alice recovers $Z_0^n$ by information reconciliation and obtains
$Z_1^n=Z_0^n\oplus D^n$. By~\eqref{eq:sym}, $Z^n$ and
$Z^n\oplus D^n$ have the same conditional distribution given
$\preA^n$. Thus the same decoder works for either choice, and
$M$ reveals nothing about $B$ to Alice.

The hash length needed for reconciliation is approximately
$nH(Z|\preA)$ bits. Since Bob knows $Z^n$, his uncertainty about
$Z_{\bb}^n$ before the hash exchange is $nH(D|\preB)$ bits.
Revealing $\Phi$ costs at most the hash length in privacy
amplification. This accounts for the difference of conditional
entropies in the following bound.

\subsection{Main Theorem}
For $\Delta>0$, set
\begin{align}
 \kappa&=\lceil n(H(Z|\preA)+\Delta)\rceil,\notag\\
 \ell&=\lfloor n(H(D|\preB)-\Delta)\rfloor-\kappa.
 \label{eq:lengths}
\end{align}
Fig.~\ref{fig:exchange} shows the public discussion after preprocessing.
Running Protocol~\ref{prot:main} with these parameters whenever
$\ell>0$ yields the following theorem.

\begin{theorem}\label{thm:main}
For any preprocessing procedure satisfying~\eqref{eq:sym},
\begin{equation}
 \boxed{\COT(W)\ge [H(D|\preB)-H(Z|\preA)]^+.}\label{eq:general}
\end{equation}
\end{theorem}

\begin{figure}[!t]
\begin{protocol}{String OT via linear universal hashing}
\label{prot:main}
\item[] \hspace*{-\leftmargin}\textbf{Preprocessing}
\item
With inputs $(K_0,K_1)$ and $B$ held aside, run $n$ independent
copies of the procedure. Alice obtains $(\preA^n,D^n)$ and Bob
obtains $(\preB^n,Z^n)$.

\item[] \hspace*{-\leftmargin}\textbf{Common OT protocol}
\item \textbf{Information reconciliation.}
Alice uses fresh randomness to draw $F$ uniformly from a linear UHF
$\mathcal F$ of maps $(\F^r)^n\to\{0,1\}^\kappa$. She computes $\Phi=F(D^n)$, and sends $(F,\Phi)$ to Bob.
Bob sends Alice
\[
 M=F(Z^n)\oplus B\Phi=F(Z^n\oplus BD^n).
\]
Using an information reconciliation decoder for $(Z,\preA)$, Alice sets
\begin{align*}
 \widehat Z_0^n&=\dec(\preA^n,F,M),\\
 \widehat Z_1^n&=\widehat Z_0^n\oplus D^n.
\end{align*}

\item \textbf{Privacy amplification.}
Alice independently draws $G$ uniformly from a UHF $\mathcal G$
of maps $(\F^r)^n\to\{0,1\}^\ell$. She computes $S_0=G(\widehat Z_0^n)$ and $S_1=G(\widehat Z_1^n)$,
and sends $G$ to Bob. Bob sets $\widehat S_B=G(Z^n)$.

\item \textbf{Message transmission.}
Alice sends $C_0=K_0\oplus S_0$ and $C_1=K_1\oplus S_1$.
Bob outputs $\widehat K_B=C_B\oplus\widehat S_B$.
\end{protocol}
\end{figure}

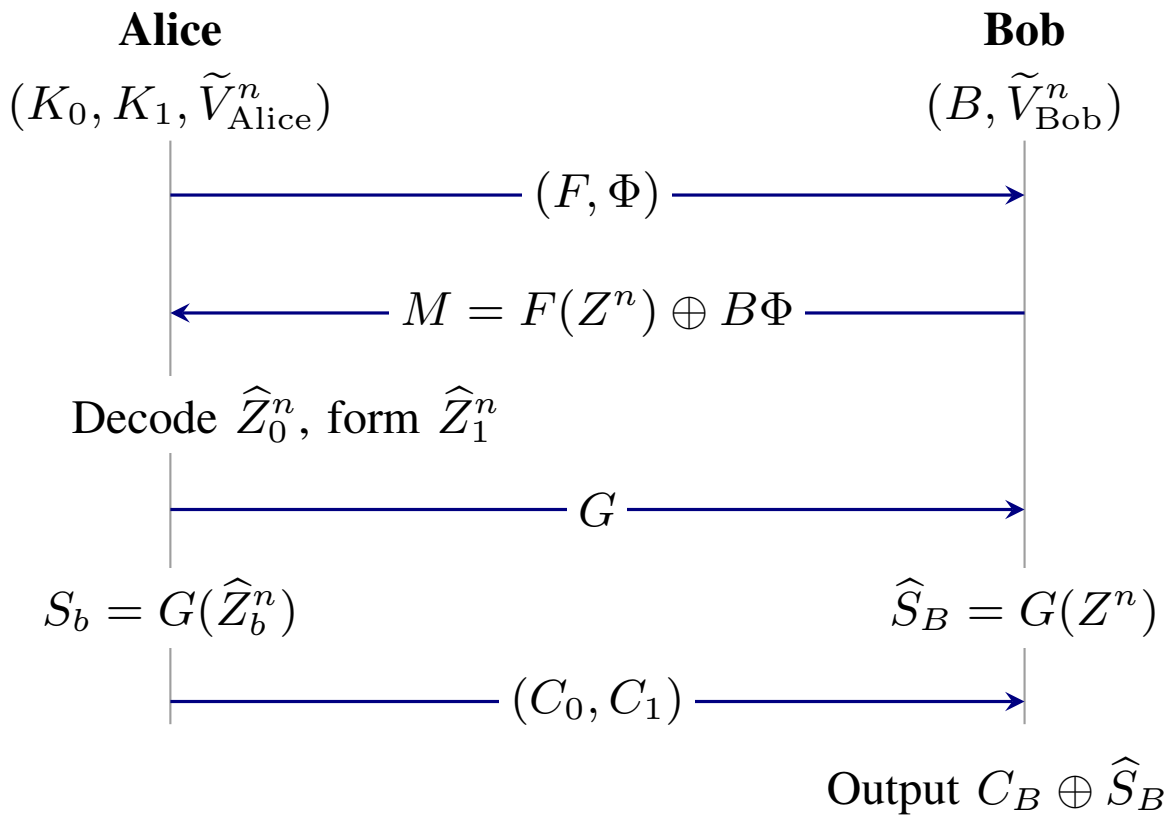
\begin{figure}[t]
\centering
\begin{tikzpicture}[x=1cm,y=1cm,>=stealth,font=\small,
  msg/.style={draw=blue!50!black,semithick,->},
  note/.style={fill=white,inner sep=2pt}]
 \node at (0,0) {\textbf{Alice}};
 \node at (5.65,0) {\textbf{Bob}};
 \node at (0,-.46) {$(K_0,K_1,\preA^n)$};
 \node at (5.65,-.46) {$(B,\preB^n)$};
 \foreach \x in {0,5.65}{\draw[black!38] (\x,-.74)--(\x,-4.60);}
 \draw[msg] (0,-1.1)--node[note] {$(F,\Phi)$} (5.65,-1.1);
 \draw[msg] (5.65,-1.88)--node[note] {$M=F(Z^n)\oplus B\Phi$} (0,-1.88);
 \node[note,anchor=west] at (-.73,-2.55) {Decode $\widehat Z_0^n$, form $\widehat Z_1^n$};
 \draw[msg] (0,-3.18)--node[note] {$G$} (5.65,-3.18);
 \node[note] at (0,-3.83) {$S_b=G(\widehat Z_b^n)$};
 \node[note] at (5.65,-3.83) {$\widehat S_B=G(Z^n)$};
 \draw[msg] (0,-4.45)--node[note] {$(C_0,C_1)$} (5.65,-4.45);
 \node[anchor=east] at (6.73,-5.01) {Output $C_B\oplus\widehat S_B$};
\end{tikzpicture}
\caption{Public discussion after preprocessing in
Protocol~\ref{prot:main}. Only the return message $M$ depends
directly on the choice. The two final transmissions can be combined.}
\label{fig:exchange}
\end{figure}

\subsection{Proof of Theorem~\ref{thm:main}}\label{sec:proof}
We show that Protocol~\ref{prot:main} satisfies
\eqref{eq:corr}--\eqref{eq:rec}. Since the parties repeat
preprocessing independently $n$ times,~\eqref{eq:sym} gives
\begin{equation}
 P_{Z^n\mid\preA^n}=P_{Z^n\oplus D^n\mid\preA^n}.
 \label{eq:targetlaw}
\end{equation}
Thus, given Alice's observations, the two candidates have the
same distribution.

\begin{samepage}
\noindent\emph{Correctness.}
Bob sends $M=F(Z_0^n)$, where $Z_0^n$ is $Z^n$ if $B=0$ and
$Z^n\oplus D^n$ if $B=1$. By~\eqref{eq:targetlaw}, the decoder
designed for $Z^n$ has the same error probability in both cases.
With $\kappa$ as in~\eqref{eq:lengths}, information reconciliation
therefore gives
\[
 \Pr[\widehat Z_0^n\ne Z_0^n]\to0.
\]
Whenever $\widehat Z_0^n=Z_0^n$, we have $\widehat Z_B^n=Z^n$
by~\eqref{eq:ordered}. Hence
\[
 \widehat K_B=C_B\oplus G(Z^n)=C_B\oplus S_B=K_B.
\]
Thus, for every $\epsilon>0$,
\eqref{eq:corr} holds for all sufficiently large $n$.\par
\end{samepage}

\noindent\emph{Sender privacy.}
To establish the secrecy of the unchosen message $K_{\bb}$,
note that
\[
 K_{\bb}=C_{\bb}\oplus S_{\bb}.
\]
For each fixed value of $\viewB$, the ciphertext $C_{\bb}$ is
known. Hence the conditional distributions of $K_{\bb}$ and
$S_{\bb}$ differ only by a permutation and are equally distant
from the uniform distribution. Averaging over $\viewB$ gives
\begin{equation}
 \begin{aligned}
 &\tv(P_{K_{\bb}\viewB},\unif\times P_{\viewB})\\
 &\qquad=\tv(P_{S_{\bb}\viewB},\unif\times P_{\viewB}).
 \end{aligned}
 \label{eq:tvbound}
\end{equation}
Thus, to prove~\eqref{eq:send}, it suffices to show that $S_{\bb}$
is asymptotically uniform and independent of $\viewB$.

Let $V$ denote Bob's view just before Alice encrypts $K_0$ and
$K_1$ with the one-time pads $S_0$ and $S_1$, respectively.
Since $M$ is determined by $(B,\preB^n,F,\Phi)$, we can write
\[
 V=(B,\preB^n,F,\Phi,G).
\]
Bob's final view $\viewB$ is then equivalent to $(V,C_0,C_1)$.
The pair $(K_0,K_1)$ is uniform and independent
of $(S_0,S_1,V)$, and so is $(C_0,C_1)$. Thus, given $V$, the
ciphertexts reveal no further information about $S_{\bb}$.

Since $\widehat Z_1^n=\widehat Z_0^n\oplus D^n$, it follows
from~\eqref{eq:ordered} and the correctness proof that
\[
 \Pr[S_{\bb}\ne G(Z^n\oplus D^n)]
 \le \Pr[\widehat Z_0^n\ne Z_0^n]\to0.
\]
As $B$ is independent of $(Z^n,D^n,\preB^n,F,\Phi,G)$,
it remains to show that $G(Z^n\oplus D^n)$ is asymptotically
uniform and independent of $(\preB^n,F,\Phi,G)$.

Since $Z$ is a function of $\preB$,
\[
 H(Z\oplus D|\preB)=H(D|\preB).
\]
With $\ell$ as in~\eqref{eq:lengths} and $\Phi$ of length $\kappa$,
the claim follows by applying privacy amplification
(Section~\ref{sec:irpa}) to the $n$ i.i.d.\ copies of
$(Z\oplus D,\preB)$.
Thus, for every $\delta_1>0$, \eqref{eq:send} holds for all
sufficiently large $n$.

\noindent\emph{Receiver privacy.}
Since $B$ is a uniform bit,
\[
 \tv(P_{B\viewA},P_B P_{\viewA})=0
 \Leftrightarrow
 P_{\viewA\mid B=0}=P_{\viewA\mid B=1}.
\]
Alice's final view is equivalent to $(K_0,K_1,\preA^n,F,G,M)$.
Since $(K_0,K_1,G)$ is independent of $(B,\preA^n,F,M)$
and $B$ is independent of $(\preA^n,F)$, it suffices to show
that the conditional law of $M$ given $(\preA^n,F)$ does not
depend on $B$. Since $(B,F)$ is independent of the preprocessing,
\eqref{eq:targetlaw} gives
\begin{align*}
 P_{M\mid\preA^n,F,B=0}
 &=P_{F(Z^n)\mid\preA^n,F}\\
 &=P_{F(Z^n\oplus D^n)\mid\preA^n,F}\\
 &=P_{M\mid\preA^n,F,B=1}.
\end{align*}
Thus, \eqref{eq:rec} holds with $\delta_2=0$ for every $n$.

\noindent\emph{Achievable rate.}
If $H(D|\preB)\le H(Z|\preA)$, the bound is trivial.
Otherwise, choose $0<2\Delta<H(D|\preB)-H(Z|\preA)$.
Then~\eqref{eq:lengths} gives $\ell>0$ for all sufficiently large
$n$ and
\[
 \lim_{n\to\infty}\frac{\ell}{n}
 =H(D|\preB)-H(Z|\preA)-2\Delta.
\]
For any $R<H(D|\preB)-H(Z|\preA)$, we can choose \mbox{$\Delta>0$}
small enough that $\ell/n\ge R$ for all sufficiently large $n$.
This proves~\eqref{eq:general}.
\hfill\IEEEQED

\section{Application to the Binary Symmetric Channel}\label{sec:bsc}

For a BSC with crossover probability $p\in[0,1/2]$, the input
$X$ and output $Y$ satisfy
\[
 Y=X\oplus E,
\]
where the noise $E\sim\Bern(p)$ is independent of $X$.

\subsection{Preprocessing}
Alice and Bob follow Protocol~\ref{prot:bsc} for preprocessing.
Their resulting views are
\[
 \preA=(X,T,D),\qquad \preB=(Y,N,T).
\]

\begin{figure}[!t]
\begin{protocol}{One-use preprocessing for the BSC}
\label{prot:bsc}
\item Alice draws $X\sim\Bern(1/2)$ and sends it through the
BSC. Bob observes $Y$.
\item Bob draws $N\sim\Bern(p)$ independently of $(X,E)$.
He sets $Z=N$ and publicly sends the bit $T=Y\oplus N$.
\item Alice sets $D=X\oplus T$.
\end{protocol}
\end{figure}

\subsection{Verification of Conditional Symmetry}
By Protocol~\ref{prot:bsc},
\begin{equation}
 D=E\oplus N,\qquad Z=N,\qquad Z\oplus D=E.
 \label{eq:noise}
\end{equation}
The random variables $X$, $E$, and $N$ are mutually independent,
and $E$ and $N$ have the same distribution. Thus, exchanging $E$
and $N$ preserves the joint distribution of $(X,E,N)$.

Since
\[
 D=E\oplus N,\qquad T=X\oplus E\oplus N,
\]
this exchange leaves Alice's view $\preA=(X,T,D)$ unchanged.
By~\eqref{eq:noise}, it interchanges $Z$ and $Z\oplus D$. Hence
\[
 P_{Z|\preA}=P_{Z\oplus D|\preA}.
\]

\subsection{Achievable Rate}
\begin{corollary}\label{cor:bsc}
For $0\le p\le 1/2$,
\begin{equation}
 \boxed{\COT(\BSC(p))\ge h(2p(1-p))-h(p).}
 \label{eq:bsc}
\end{equation}
\end{corollary}
\begin{IEEEproof}
From~\eqref{eq:noise}, we have
\[
 \Pr[D=1]=2p(1-p),\qquad H(D|N)=h(p).
\]
Since $T=X\oplus D$ and $X$ is independent of $(N,D)$,
\begin{align*}
 H(Z|\preA)&=H(N|X,D)\\
           &=H(N|D)\\
           &=H(N)+H(D|N)-H(D)\\
           &=2h(p)-h(2p(1-p)).
\end{align*}
The uniform input $X$ makes $Y$ independent of $(E,N)$.
Since $T=Y\oplus N$ and $D=E\oplus N$,
\[
 H(D|\preB)=H(E|Y,N)=H(E)=h(p).
\]
Substituting these expressions into~\eqref{eq:general} gives~\eqref{eq:bsc}.
\end{IEEEproof}

\subsection{Comparison of Bounds}
\begin{figure}[t]
\centering
\ifdim\columnwidth<\textwidth
  \includegraphics[width=\linewidth]{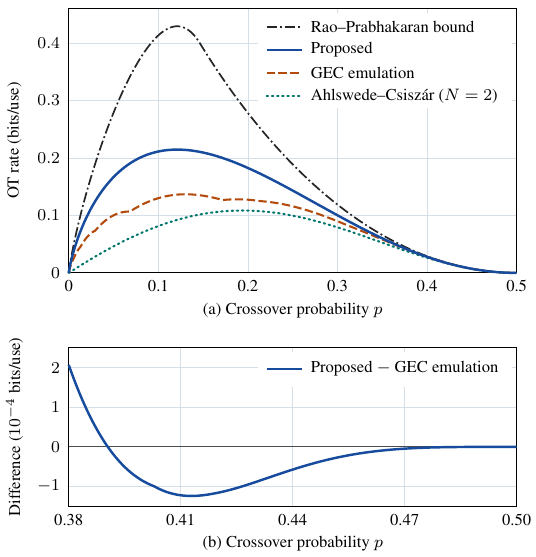}
\else
  \includegraphics[width=.54\linewidth]{figures/bsc-rates.pdf}
\fi
\caption{(a) Bounds on the OT capacity of the BSC. At each $p$,
the dashed curve shows the maximum of the GEC-based rates
evaluated here. (b) The proposed rate minus the GEC emulation
rate shown in (a).}
\label{fig:rates}
\end{figure}
\emph{Numerical comparison.}
Fig.~\ref{fig:rates}(a) compares the rate in Corollary~\ref{cor:bsc}
with those obtained by GEC emulation~\cite{swy,sw}.\footnote{%
We evaluated zero to 12 rounds of recursive erasure emulation~\cite{swy},
with or without subsequent polarization~\cite[Sec.~VI]{sw}. For
polarization, we used $N=2^s$, $1\le s\le 12$, in~\cite[eq.~(11)]{sw}
and also considered interactive key agreement for $N=4$~\cite[Sec.~V]{sw}.
For the unchosen set in the latter scheme, we conditioned on the
erasure output $\widetilde Y_{1,1}$.
We varied $p$ in steps of $10^{-4}$ and refined the search near the
extrema and the crossing. Relative differences are measured with
respect to the GEC emulation rate in Fig.~\ref{fig:rates}(a),
excluding the endpoints where both rates vanish.}
We also plot the two-use rate of Ahlswede and
Csisz\'ar~\cite[Example~1]{ac} and the upper bound of Rao and
Prabhakaran~\cite{rp}.

At every grid point from $p=0.0001$ to $p=0.3904$, the proposed
rate exceeds the GEC emulation rate shown in Fig.~\ref{fig:rates}(a).
Among the grid points and the additional points evaluated in the
local search, the largest relative gain was approximately
$78.36\%$ at $p\simeq 0.06844$.

The difference in Fig.~\ref{fig:rates}(b) changes sign at
$p\simeq 0.39047$. At higher crossover probabilities, the largest
relative shortfall we observed was approximately $0.65\%$ at
$p\simeq 0.42478$.

The upper bound in Fig.~\ref{fig:rates}(a) follows
from~\eqref{eq:rp} by taking $Q=X\oplus J$ with
$J\sim\Bern(t)$ independent of $(X,Y)$. Since both $H(Q|Y)$ and
$H(Y|Q)$ are at most $H(Q\oplus Y)$, we obtain
\[
 \COT(\BSC(p))\le\min_{0\le t\le1/2}
 \{2h(p+(1-2p)t)-h(t)-h(p)\}.
\]

\emph{Low-noise asymptotics.}
We next compare how closely our lower bound and that of
Mergen~\cite{mergen} approach the upper bound $h(p)$ obtained
from~\eqref{eq:ac} as $p\downarrow 0$.
Mergen's alternating-reserve protocol uses interactive parity
checks on blocks of channel uses. In our construction, Bob
generates an independent copy of the channel noise. Alice uses
the modulo-two sum of the two noise sequences as side information
to recover both sequences from the hash returned by Bob.

Since $h(x)=x\log_2(1/x)+x\log_2 e+O(x^2)$ as $x\downarrow 0$,
our lower bound satisfies
\[
  h(2p(1-p))-h(p)=h(p)-2p+o(p)
\]
as $p\downarrow 0$. Mergen~\cite[Cor.~1]{mergen}
obtained the lower bound
\[
  h(p)-c^\ast p+o(p),
\]
where $7.9177\le c^\ast\le 7.9178$. Since $c^\ast>2$,
our lower bound is strictly larger for all sufficiently
small $p>0$.

\begin{samepage}
\section{Application to the Ternary Typewriter Channel}
\label{sec:ternary}
For the ternary typewriter channel $W_3$, the input $X$ and
output $Y$ take values in $\mathbb Z_3$ and satisfy
\[
 Y=(X+E)\bmod 3,
\]
where $E\sim\Bern(1/2)$ is independent of $X$.\par
\end{samepage}

\subsection{Preprocessing}
Define the injection $\phi:\mathbb Z_3\to\F^2$ by
\[
 \phi(0)=00,\quad \phi(1)=01,\quad \phi(2)=10,
\]
and let $d_x=\phi(x)\oplus\phi(x+1)$ for $x\in\mathbb Z_3$.

For $0\le q\le 1$, Alice and Bob follow Protocol~\ref{prot:ternary}
without public discussion. Their resulting views are
\[
 \preA=(X,A,D),\qquad \preB=(Y,Z).
\]

\begin{figure}[!t]
\begin{protocol}{One-use preprocessing for $W_3$}
\label{prot:ternary}
\item Alice draws $X$ uniformly on $\mathbb Z_3$ and sends it
through $W_3$. Bob observes $Y$.
\item Alice draws $A\sim\Bern(q)$ independently of $(X,E)$ and
sets $D=A d_X$.
\item Bob sets $Z=\phi(Y)$.
\end{protocol}
\end{figure}

\subsection{Verification of Conditional Symmetry}
Given $X=x$, $Z$ takes the values $\phi(x)$ and $\phi(x+1)$
with equal probability. Since $A$ is independent of $(X,E)$ and
$D=A d_X$, conditioning further on $A$ and $D$ leaves these
probabilities unchanged.
If $A=0$, then $D=00$ and $Z\oplus D=Z$.
If $A=1$, then $D=d_x$ and
\begin{align*}
 \phi(x)\oplus D&=\phi(x+1),\\
 \phi(x+1)\oplus D&=\phi(x).
\end{align*}
Thus, in either case,
\[
 P_{Z|\preA}=P_{Z\oplus D|\preA}.
\]

\subsection{Capacity Characterization}
\begin{corollary}\label{cor:ternary}
For the ternary typewriter channel,
\begin{equation}
 \boxed{\COT(W_3)=\log_2 3-1.}\label{eq:w3}
\end{equation}
\end{corollary}
\begin{IEEEproof}
Given $\preA$, $Z$ is uniform over two labels. Thus
\[
 H(Z|\preA)=1.
\]
For uniform $X$, the inputs $y$ and $y-1$ are equally likely
given $Y=y$. The values $00$, $d_y$, and $d_{y-1}$ are distinct.
Thus, $D=A d_X$ has the conditional distribution
\begin{equation}
 \begin{array}{c|ccc}
 d & 00 & d_y & d_{y-1}\\ \hline
 P_{D|Y}(d|y) & 1-q & q/2 & q/2
 \end{array}.
 \label{eq:three}
\end{equation}
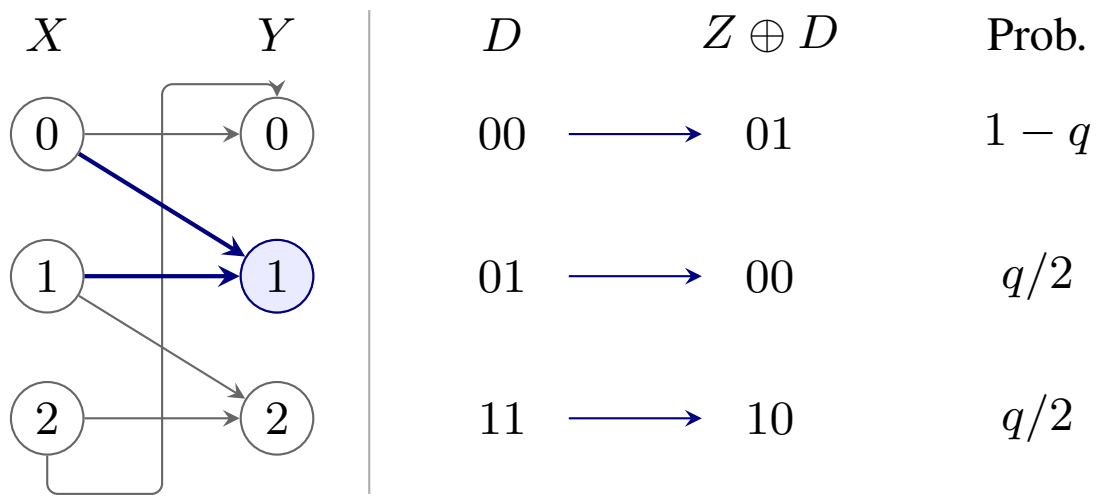
\begin{figure}[t]
\centering
\begin{tikzpicture}[>=stealth,font=\small,
 vertex/.style={circle,draw=black!60,inner sep=1pt,minimum size=4.8mm},
 chosen/.style={fill=blue!8,draw=blue!50!black}]
 \node at (0,0) {$X$};
 \node at (1.52,0) {$Y$};
 \foreach \i in {0,1,2}{
   \node[vertex] (x\i) at (0,-.66-.94*\i) {$\i$};
   \node[vertex] (y\i) at (1.52,-.66-.94*\i) {$\i$};
 }
 \foreach \a/\b in {0/0,1/2,2/2}{
   \draw[->,black!60] (x\a)--(y\b);
 }
 \draw[->,black!60,rounded corners=2pt] (x2.south)--(0,-3.04)
    --(.76,-3.04)--(.76,-.33)--(1.52,-.33)--(y0.north);
 \node[vertex,chosen] at (y1) {$1$};
 \foreach \a in {0,1}{\draw[->,blue!50!black,thick] (x\a)--(y1);}
 \draw[black!32] (2.13,.16)--(2.13,-3.04);
 \node at (3.01,0) {$D$};
 \node at (4.78,0) {$Z\oplus D$};
 \node at (6.55,0) {Prob.};
 \foreach \y/\d/\v/\p in {-.66/00/01/{1-q},-1.6/01/00/{q/2},-2.54/11/10/{q/2}}{
   \node at (3.01,\y) {$\d$};
   \draw[->,blue!50!black] (3.45,\y)--(4.33,\y);
   \node at (4.78,\y) {$\v$};
   \node at (6.55,\y) {$\p$};
 }
\end{tikzpicture}
\caption{At left, each input has two equiprobable outputs.
At right, when $Y=1$, the possible inputs are $0$ and $1$.
The label $Z=01$ can stay fixed or move to either other label.
The three rows have equal probability at $q=2/3$.}
\label{fig:ternary}
\end{figure}
For $q=1$, Alice always exchanges the labels. By~\eqref{eq:three},
$H(D|Y)=1$, so the rate in~\eqref{eq:general} is zero.

If Alice leaves the labels unchanged with probability $1/3$
($q=2/3$), the three values in~\eqref{eq:three} are equally
likely for every $y$ (Fig.~\ref{fig:ternary}). Since $Z=\phi(Y)$,
\[
 H(D|\preB)=H(D|Y)=\log 3.
\]
Substituting these entropies into~\eqref{eq:general} gives
\[
 \COT(W_3)\ge\log 3-1.
\]
For any input distribution,
\[
 I(X\wedge Y)=H(Y)-1\le\log 3-1.
\]
The reverse inequality follows from~\eqref{eq:ac}.
\end{IEEEproof}

\subsection{Comparison with the Multi-Letter Construction}
Our multi-letter construction~\cite{sita,scis} required distinct
labels for the $2^k$ possible outputs of each admissible input
block. We bounded the rate in terms of the Hamming distance
between the two candidate sequences. We then used the
probabilistic method to prove that for each $k$ there exists a
labeling that achieves a rate within $2/k$ bits per use of
capacity~\cite[eq.~(20)]{scis}.

With the single-letter preprocessing in Protocol~\ref{prot:ternary},
the bound in Theorem~\ref{thm:main} is tight when $Z\oplus D$ is
uniform over the three labels given $Y$. By~\eqref{eq:three},
this condition reduces to
\[
 1-q=q/2 \quad\Longleftrightarrow\quad q=2/3.
\]
Thus, allowing the two candidates to coincide with probability
$1/3$ on each use suffices to achieve rates arbitrarily close to
$\log_2 3-1$ bits per use with the same OT protocol as for the BSC.

\section{Conclusion}\label{sec:conclusion}

In this paper, we proposed a general OT construction that
directly exploits the input--output relation of a noisy channel
without GEC emulation. A key feature of our construction is
that Alice, the OT sender, acts as the decoder in information
reconciliation. By exploiting the linearity of universal hash
functions, Alice can recover two candidate sequences while
preserving the privacy of Bob's choice.

By interpreting the multi-letter labeling scheme as zero-error
source coding with side information at the decoder, we
generalized its underlying idea using Slepian--Wolf coding.
The resulting achievable rate reflects the trade-off between
the randomness available for privacy amplification and the
cost of information reconciliation.

For the BSC, by having Bob generate an independent copy of
the channel noise, we obtained a lower bound that exceeds
the achievable rates of all the GEC emulation schemes evaluated
in this paper for a range of crossover probabilities.

For the ternary typewriter channel, explicit single-letter
preprocessing provides $\log_2 3$ bits of randomness per
channel use for privacy amplification at a reconciliation
cost of one bit per channel use. The difference between these
two quantities matches the upper bound, establishing the OT
capacity of $\log_2 3-1$ bits per channel use. This result
demonstrates that attaining the OT capacity does not necessarily
require preprocessing that guarantees zero-error recovery
at Alice.

An open problem is to develop a systematic method for designing
preprocessing procedures that satisfy the symmetry condition
in~\eqref{eq:sym} and maximize the difference between the two conditional
entropies for general DMCs. It is also of interest to investigate
to what extent multi-letter preprocessing or recursive extensions
of the proposed scheme can further improve the achievable rate.

\section*{Acknowledgment}
The authors used OpenAI's ChatGPT to explore ideas for protocol
design. They also used OpenAI Codex to help draft and revise the
manuscript, check the proofs and numerical results in
Sections~\ref{sec:general}--\ref{sec:ternary}, and prepare
Figs.~\ref{fig:exchange}--\ref{fig:ternary}.

\ifdim\columnwidth<\textwidth
  \IEEEtriggeratref{17}
\fi
\bibliographystyle{IEEEtran}
\bibliography{references}
\end{document}